\documentclass[twocolumn, prl, superscriptaddress,notitlepage]{revtex4-2}

\usepackage{xeCJK}
\usepackage{braket}
\usepackage{amsmath}
\usepackage{amsfonts}
\usepackage{amssymb}
\usepackage[normalem]{ulem}
\usepackage{xcolor}

\usepackage{graphicx}
\usepackage[colorlinks=true, linkcolor=blue, citecolor=blue, urlcolor=blue]{hyperref}

\begin{document}

\title{Bias-Field-Enhanced Rotation Sensing with Solid-State Spins}

\author{Yicheng Xiao}
\affiliation{
    International Center for Quantum Materials, School of Physics, Peking University, Beijing 100871, People's Republic of China}
\affiliation{Beijing Key Laboratory of Quantum Devices, Peking University, Beijing 100871, People's Republic of China}
\author{Siyu Li}
\affiliation{
    International Center for Quantum Materials, School of Physics, Peking University, Beijing 100871, People's Republic of China}
\affiliation{Beijing Key Laboratory of Quantum Devices, Peking University, Beijing 100871, People's Republic of China}
\author{Yifan Shi}
\affiliation{
    International Center for Quantum Materials, School of Physics, Peking University, Beijing 100871, People's Republic of China}
\affiliation{Beijing Key Laboratory of Quantum Devices, Peking University, Beijing 100871, People's Republic of China}
\author{Aoqin Liang}
\affiliation{
    International Center for Quantum Materials, School of Physics, Peking University, Beijing 100871, People's Republic of China}
\affiliation{Beijing Key Laboratory of Quantum Devices, Peking University, Beijing 100871, People's Republic of China}
\author{Xiaokang Li}
\affiliation{
    International Center for Quantum Materials, School of Physics, Peking University, Beijing 100871, People's Republic of China}
\affiliation{Beijing Key Laboratory of Quantum Devices, Peking University, Beijing 100871, People's Republic of China}
\author{Peixi Xia}
\affiliation{
    International Center for Quantum Materials, School of Physics, Peking University, Beijing 100871, People's Republic of China}
\affiliation{Beijing Key Laboratory of Quantum Devices, Peking University, Beijing 100871, People's Republic of China}
\author{Yanxi Wu}
\affiliation{
    International Center for Quantum Materials, School of Physics, Peking University, Beijing 100871, People's Republic of China}
\affiliation{Beijing Key Laboratory of Quantum Devices, Peking University, Beijing 100871, People's Republic of China}

\author{Bozu Zhang}
\affiliation{
    International Center for Quantum Materials, School of Physics, Peking University, Beijing 100871, People's Republic of China}
\affiliation{Beijing Key Laboratory of Quantum Devices, Peking University, Beijing 100871, People's Republic of China}

\author{Guoqing Wang}\email[]{gq\_wang@pku.edu.cn}
\affiliation{
    International Center for Quantum Materials, School of Physics, Peking University, Beijing 100871, People's Republic of China}
\affiliation{Beijing Key Laboratory of Quantum Devices, Peking University, Beijing 100871, People's Republic of China}

\begin{abstract}
Solid-state spin gyroscopes are promising candidates for inertial sensing, owing to their compact size and long-term stability under ambient conditions, yet their sensitivity is constrained by limited rotation-induced phase accumulation. In diamond nitrogen-vacancy (NV) centers, the adiabatic reorientation of nuclear spin polarization offers an alternative means of sensing rotation. However, the magnetic-field response of the NV Hamiltonian remains capped by the electron gyromagnetic ratio. Here, we show that a bias field fixed to the diamond can nevertheless produce closely spaced electron-nuclear eigenstates whose nuclear polarization is exceptionally sensitive to minute mechanical tilts. For a 500 G laboratory field and a 0.5 G residual field, we predict sensitivity gains of approximately 500 over hyperfine-enhanced sensing and $10^4$ over nuclear-spin Ramsey sensing at equal readout efficiency. We further derive a scaling law for the nuclear polarization lifetime, which can exceed the electron spin relaxation time by two orders of magnitude. These findings point to the potential of engineering the angular response of long-lived spin states for high-precision inertial sensing with existing solid-state spin technology.
\end{abstract}

\maketitle

\textit{Introduction.---} Solid-state spins, particularly NV centers in diamond, have enabled a broad range of quantum sensing applications~\cite{maze2008nanoscale,wang2021nanoscale,wang2022sensing,thiel2019probing,degen2017quantum,rovny2024nanoscale}.
The long-term stability and potential for miniaturization of NV-based rotation sensors make them attractive for navigation where satellite signals are unavailable~\cite{escobar2018r}. Most existing NV rotation-sensing protocols use Ramsey-based sequences to measure the rotation-induced phase accumulated by a spin superposition state~\cite{ledbetter2012gyroscopes,soshenko2021nuclear,jarmola2021demonstration,ajoy2012stable}. State-of-the-art NV-based gyroscopes have demonstrated sensitivities as low as $4.7 \text{ deg}/\sqrt{\text{s}}$~\cite{soshenko2021nuclear,jarmola2021demonstration},  whereas leading atom-interferometric and large ring-laser gyroscopes have achieved sensitivities several orders of magnitude better~\cite{savoie2018interleaved,dickerson2013multi,schreiber2013invited,dutta2016continuous,shaeffer2013mems}. In atom interferometers, the rotation-induced Sagnac phase can be enhanced by increasing the area enclosed by the atomic trajectories. In conventional spin gyroscopes, however, the accumulated phase is directly proportional to the mechanical rotation angle, and the available interrogation time is limited by spin dephasing.

Several approaches have been proposed to bridge the performance gap. Microwave detection could substantially improve spin readout efficiency~\cite{eisenach2021cavity,wang2024spin,wang2025cavity}. Cavity-enhanced detection of nuclear spin resonances is predicted to yield a rotation-rate sensitivity on the order of $10^{-3}~\mathrm{deg}/\sqrt{\mathrm{s}}$~\cite{wang2025cavity}. A complementary strategy is to amplify the spin response to rotation.
Hyperfine coupling between electronic and nuclear spins enhances the nuclear spin response to transverse magnetic fields~\cite{sangtawesin2016hyperfine,chen2015measurement}. In NV centers containing $^{15}$N, a small tilt of the diamond in a laboratory-fixed magnetic field can therefore rotate the nuclear spin quantization axis through a much larger angle relative to the crystal.
In the adiabatic regime, the nuclear polarization follows this axis.
Near the electronic ground-state level anticrossing, this mechanism is predicted to improve rotation-rate sensitivity by up to three orders of magnitude over conventional nuclear-spin Ramsey protocols~\cite{wang2024hyperfine}.

\begin{figure*}[ht]
    \includegraphics[width=\textwidth]{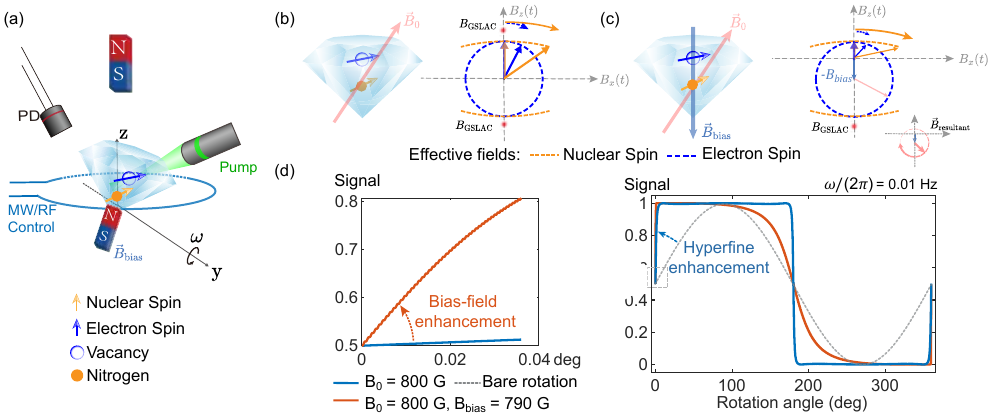}
   \caption{\label{fig:1}
\textbf{Gyroscope configuration and sensing regimes.}
(a) Schematic of a hyperfine-coupled electron-nuclear spin gyroscope for sensing transverse rotation. The field $B_0$ is fixed in the laboratory frame, while an integrated magnet provides a tunable bias field fixed in the NV frame.
(b) Hyperfine-enhanced rotation sensing. In the NV frame, the field traces a circle during each rotation period. Hyperfine coupling stretches the effective field trajectory along the transverse direction, enhancing its angular response near alignment.
(c) Bias-field-enhanced rotation sensing. A bias field initially antiparallel to $B_0$ shifts the trajectory toward the origin at alignment, further enhancing the response.
(d) Simulated signals at $\omega/(2\pi)=0.01~\mathrm{Hz}$ over a full rotation (right) and near $\theta=0$ (left). At $B_0=800~\mathrm{G}$, a bias field of $790~\mathrm{G}$ (orange) increases the slope magnitude by a factor of about 30 relative to hyperfine enhancement alone (blue). The dashed curve shows the bare rotation response. Relaxation and pure dephasing are omitted.}
\end{figure*}

Here, we show that the angular response of a nuclear spin can be amplified by tuning its energy splitting independently of the magnetic perturbation induced by rotation. Our protocol uses two magnetic fields fixed in different reference frames [Fig.~\ref{fig:1}(a)]. As the diamond rotates, the laboratory field acquires a transverse component in the crystal frame. An opposing bias field fixed to the diamond along the NV axis reduces the energy gap between the $^{15}$N nuclear spin states while preserving this transverse component. A small mechanical tilt can then rotate the nuclear quantization axis through a large angle even far from the electronic ground-state level anticrossing [Figs.~\ref{fig:1}(b)--\ref{fig:1}(d)]. We infer the rotation rate from the orientation of the nuclear polarization, which adiabatically follows this axis. For a laboratory field of $500~\mathrm{G}$ and a residual field of $10~\mathrm{G}$, we predict a rotation-rate sensitivity on the order of $10^{-2}~\mathrm{mdeg}/\sqrt{\mathrm{s}}$. This estimate assumes the shortest nuclear polarization lifetime in our model, $T_{1n}=1.5T_{1e}$, where $T_{1e}$ is the electron spin relaxation time.
Our analysis of polarization loss reveals that the lifetime increases as the rotation rate decreases, even at fixed angular gain. In the slow-rotation regime, the polarization decays as $\exp[-(t/T_{1n})^3]$ and can persist for many electron spin relaxation times.
Extending the interrogation time in this regime could further improve sensitivity to slow rotations by allowing a larger tilt to develop before readout.

\textit{System.---} Our protocol uses $^{15}\mathrm{N}$V centers in diamond, in which the nuclear spin ($I=1/2$) and electron spin ($S=1$) are coupled by the hyperfine interaction. We define the NV symmetry axis, directed from the nitrogen atom toward the vacancy, as $\hat{z}_{\text{NV}}$. This axis is initially aligned with the laboratory $\hat{z}$ axis, and all subsequent analysis is performed in the NV frame. For a total magnetic field $\vec{B}$ and a diamond rotation at angular velocity $\vec{\omega}=-\omega\hat{y}$, the Hamiltonian in the NV frame is
\begin{align}
H &= D S_z^2 + A_{zz} S_z I_z + A_{\perp}(S_x I_x + S_y I_y)\nonumber \\
  &\quad + \gamma_e \vec{B} \cdot \vec{S} + \gamma_n \vec{B} \cdot \vec{I} + \omega(S_y+I_y),
\label{eq:Hamiltonian}
\end{align}
where $D=(2\pi)2.87~\mathrm{GHz}$ is the zero-field splitting. The constants $A_{zz}=(2\pi)3.03~\mathrm{MHz}$ and $A_{\perp}=(2\pi)3.65~\mathrm{MHz}$ are the longitudinal and transverse hyperfine coupling strengths, and $\gamma_e=(2\pi)2.802~\mathrm{MHz/G}$ and $\gamma_n=(2\pi)0.432~\mathrm{kHz/G}$ are the electronic and nuclear gyromagnetic ratios, respectively.

For the NV electronic spin manifold $m_S=0$, the effective nuclear-spin Hamiltonian is~\cite{wang2024hyperfine,sangtawesin2016hyperfine,chen2015measurement}
\begin{equation}
    H_{0}^{(n)}=\gamma_n(B_z I_z+\alpha_0 B_x I_x).
\end{equation}
Here we retain the leading longitudinal Zeeman splitting and neglect the inertial term for $|\omega|\ll\gamma_n|B_z|$ near alignment. The enhancement factor $\alpha_0$ arises from electron-nuclear hyperfine coupling and depends on the longitudinal magnetic field~\cite{SOM,wang2024hyperfine}. Near the ground-state level anticrossing (GSLAC) at $B_z\simeq1024~\mathrm{G}$, strong electron-nuclear mixing can bring the transverse response to the scale set by $\gamma_e/\gamma_n\simeq6.5\times10^3$~\cite{wang2024hyperfine,wang2024emulated,chen2015measurement,sangtawesin2016hyperfine,oon2022ramsey}.

Initialized along $\hat{z}_{\text{NV}}$, the nuclear spin adiabatically follows the effective field $\vec{B}_{z}+\alpha_0\vec{B}_x$  when its direction changes slowly compared with the nuclear precession frequency [Fig.~\ref{fig:1}(b)]. The electron-spin quantization axis remains approximately aligned with $\hat{z}_{\text{NV}}$ because of the large zero-field splitting $D$. We infer the rotation angle from the nuclear spin projection along $\hat{x}_{\text{NV}}$. In the absence of relaxation, the ideal signal is
\begin{equation}
S(\omega,t)=\operatorname{Tr}\!\left[
\rho(\omega,t)
\left(\ket{0}_e\bra{0}_e\otimes\ket{x}_n\bra{x}_n\right)
\right],
\label{eq:projection}
\end{equation}
where $\rho(\omega,t)$ is the joint electron-nuclear density matrix. Near alignment, the change in this population is proportional to the tilt of the nuclear quantization axis.

\begin{figure*}[t]
    \includegraphics[width=\linewidth]{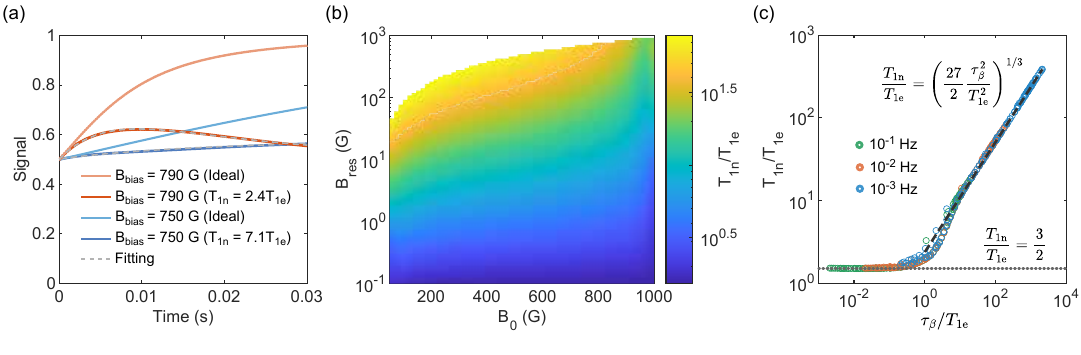}
   \caption{
    \textbf{Bias-field-enhanced spin response and nuclear lifetime.}
    (a) Simulated spin evolution under $B_0=800$ G and a rotation rate of $\omega/(2\pi)=10$ mHz, comparing bias fields of $B_{\text{bias}}=790$ G (orange) and 750 G (blue). The light-colored curves show the ideal nuclear response $S_{\text{ideal}}$, assuming no electron spin relaxation, while the dark-colored curves show the evolution including electron spin relaxation $S_{\text{real}}$. The grey dashed lines show fits to the simulated signals with electron spin relaxation.
    (b) Dependence of the nuclear lifetime on the external field $B_0$ and the residual field $B_{\text{res}}=B_0-B_{\text{bias}}$, with rotation rate $\omega/(2\pi)=0.001$ Hz. For a given $B_0$, the nuclear polarization lifetime decreases as $B_{\text{res}}$ is reduced over the range shown.
    (c) Nuclear lifetime $T_{1\text{n}}$ as a function of the characteristic tilt time $\tau_{\beta}$, with both quantities normalized by the electron lifetime $T_{1\text{e}}=5$ ms. The data for different rotation rates and bias fields follow a common scaling relation. This is consistent with the theoretical predictions of a minimum lifetime $T_{1\text{n}}=1.5T_{1\text{e}}$ in the fast-tilt regime (grey dotted line) and an extended lifetime in the small-tilt regime (black dashed line).
    }
    \label{fig:2}
\end{figure*}

\textit{Protocol.---} We introduce an additional bias field $B_{\text{bias}}$ to reduce the nuclear spin splitting and enhance the gyroscopic response, as illustrated in Fig.~\ref{fig:1}(c). A tunable bias field of amplitude $B_{\mathrm{bias}}<B_0$ is initially antiparallel to the laboratory field and remains fixed in the diamond frame
throughout the sensing interval. In the NV frame, the total field, $\left(B_0\cos(\omega t)-B_{\text{bias}}\right)\hat{z}_{\text{NV}}
    +B_0\sin(\omega t)\hat{x}_{\text{NV}}$,
traces a circle centered at $-B_{\text{bias}}\hat{z}_{\text{NV}}$. Hyperfine enhancement stretches the nuclear-spin effective-field trajectory along the transverse direction, producing the displaced ellipse shown as the orange trajectory in Fig.~\ref{fig:1}(c). At alignment, the longitudinal field is reduced to $B_{\text{res}}=B_0-B_{\text{bias}}$, whereas the transverse slope remains $\left.\partial_\theta B_x\right|_{\theta=0}=B_0$. The angular response of the nuclear quantization axis at $\theta=0$ is therefore
\begin{equation}
    \alpha = \left.\alpha_0\right|_{B_0-B_{\text{bias}}}
    \times \frac{B_0}{B_0-B_{\text{bias}}}.
\label{eq:biasenhancement}
\end{equation}
The first factor is the hyperfine enhancement~\cite{wang2024hyperfine} evaluated at the residual field. The second, $B_0/(B_0-B_{\text{bias}})$, increases as the residual field decreases.
Near alignment, we take $\alpha_0$ at its initial value. For adiabatic evolution, the projection in Eq.~(\ref{eq:projection}) then gives
\begin{equation}
 S(\omega,t)=\frac{1}{2}+
 \frac{\alpha_0 B_0\sin(\omega t)}
 {2\sqrt{\alpha_0^2 B_0^2\sin^2(\omega t)
 +(B_0\cos(\omega t)-B_{\text{bias}})^2}}.
 \label{eq:biasSignal}
\end{equation}
Near alignment, for $|\alpha\omega t|\ll1$, the signal is $S(\omega,t)\simeq(1+\alpha\omega t)/2$. Figure~\ref{fig:1}(d) shows the simulated signal over a full rotation and an enlarged view near alignment. We omit relaxation and pure dephasing to isolate the angular response. Hyperfine coupling alone (blue) steepens the signal relative to the bare rotation response (dashed). With $B_0=800~\mathrm{G}$ and $B_{\text{bias}}=790~\mathrm{G}$, the bias field (orange) increases the slope magnitude by a further factor of about 30.

\textit{Performance evaluation.---}
We simulate the nuclear-spin dynamics at different rotation rates and bias fields, including electron spin relaxation. Because the probe follows a nuclear spin eigenstate, the relevant lifetime is the polarization lifetime $T_{1n}$.  An electronic transition changes the hyperfine field and hence the axis about which the nuclear spin precesses. Repeated transitions can therefore reduce the polarization along the instantaneous nuclear quantization axis. We model electron spin relaxation with the Lindblad operators $L_{m_S,m_S'}=\sqrt{\frac{1}{3T_{1\mathrm{e}}}}\ket{m_S}\bra{m_S'}$ describing quantum jumps between electronic spin states $m_S,m_S'\in\{-1,0,+1\}$. To isolate the nuclear polarization dynamics in Fig.~\ref{fig:2}(a), we trace over the electron spin before evaluating the nuclear spin projection. The resulting probability approaches 1/2 for an unpolarized nuclear spin. We extract $T_{1n}$ by fitting the simulated signal in Fig.~\ref{fig:2}(a) to
$S_{\text{real}}-1/2=c_1[S_{\text{ideal}}(t)-1/2]\exp[-(t/T_{1n})^p]$,
where $S_{\text{ideal}}$ is the relaxation-free signal, $c_1$ sets the amplitude, and $p$ describes the shape of the decay. At fixed $B_0$ and rotation rate, reducing the bias field generally weakens the angular response and lengthens the polarization lifetime [Fig.~\ref{fig:2}(b)]. We now relate both effects to the rate at which the nuclear quantization axis tilts.

The strong longitudinal hyperfine interaction pins the nuclear spin quantization axis to $\hat{z}_{\text{NV}}$ in the $m_S=\pm1$ electronic manifolds. In the $m_S=0$ manifold, the axis follows the effective magnetic field.
Reducing the residual field $B_{\text{res}}=B_0-B_{\text{bias}}$ increases the angle $\beta$ between these axes for a given mechanical tilt. Near alignment, $\beta(t)\simeq|\alpha\omega|t$, where $\alpha$ is the total angular response in Eq.~(\ref{eq:biasenhancement}). The characteristic time for a tilt of order one radian is thus
$\tau_\beta=\frac{1}{|\alpha\omega|}=\frac{B_{\text{res}}}{|\alpha_0(B_{\text{res}})|B_0|\omega|}$. To characterize nuclear relaxation in each electronic manifold, we project the joint density matrix onto the corresponding electronic state,
$\rho^{(n)}_{m_S}(t)= \langle m_S|\rho(t)|m_S\rangle$. The trace of each block is the population of that manifold. Neglecting coherences between electronic manifolds in the effective description, the $m_S=0$ block obeys
\begin{equation}
    \dot{\rho}^{(n)}_{0}
    =-i[H_0^{(n)},\rho^{(n)}_{0}]
    +\frac{1}{3T_{1\mathrm{e}}}(\rho^{(n)}_{+1}+\rho^{(n)}_{-1})
    -\frac{2}{3T_{1\mathrm{e}}}\rho^{(n)}_{0}.
\label{eq:reduced_Lindblad}
\end{equation}
The polarization loss induced by electronic spin relaxation is quadratic in the tilt $\beta(t)\approx t/\tau_{\beta}$, so the instantaneous nuclear decay rate grows as $t^2/(T_{1e}\tau_{\beta}^2)$.
Integrating gives a decay envelope $\exp(-t^3/T_{1n}^3)$ and a characteristic lifetime
\begin{equation}
    T_{1n}/T_{1e}\approx\left(\frac{27\tau_{\beta}^2}{2T_{1e}^2}\right)^{1/3}.
\label{eq:lifetime_slow}
\end{equation}
For $\tau_\beta\gg T_{1e}$, the simulated lifetimes at different rotation rates approach the scaling predicted by Eq.~\eqref{eq:lifetime_slow} [dashed line in Fig.~\ref{fig:2}(c)]. For fast effective rotations ($\tau_{\beta}\ll T_{1e}$), substantial misalignment develops before appreciable electronic relaxation occurs. The decay becomes exponential, $\exp(-t/T_{\text{1n}})$, with a minimum relaxation timescale $T_{1n}/T_{1e}\approx1.5$, set by the population transfer rate $\frac{2}{3T_{1e}}$ out of the $m_S=0$ manifold in Eq. (\ref{eq:reduced_Lindblad}). The grey dotted line in Fig.~\ref{fig:2}(c) marks this limiting value. An extended discussion on the decay timescale and shape is included in the Supplemental Material~\cite{SOM}.

We estimate the local rotation-rate sensitivity for measurements starting near alignment. For an ensemble of $N$ spins, we take the single-shot uncertainty in the normalized signal to be $1/(2C\sqrt{N})$, where $C$ is the effective readout efficiency. With an exponential contrast envelope and a dead time $t_{\text{d}}$ per measurement, the sensitivity is
\begin{equation}
    \eta_0 = \frac{e^{t/T_{\text{1n}}}\sqrt{t+t_{\text{d}}}}{2 C \sqrt{N} \left|\partial_\omega S(t)\right|}.
\label{eq:sensitivity}
\end{equation}
Here the derivative is evaluated at fixed interrogation time $t$ using the relaxation-free signal in Eq.~(\ref{eq:biasSignal}). We take $N\sim10^{14}$, $C=2\%$ for optical readout, and $t_{\text{d}}=0.5~\mathrm{ms}$. For a conservative comparison, we use the shortest polarization lifetime in our model, $T_{1n}=1.5T_{1e}=7.5~\mathrm{ms}$, for every bias field.

\begin{figure}[tb]
    \centering
    \includegraphics[width=\linewidth]{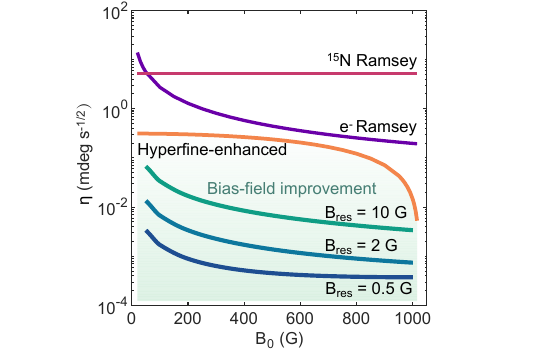}
    \caption{
    \textbf{Sensitivity improvement.}
    The predicted sensitivities of different gyroscope protocols are compared under typical experimental conditions. The $^{15}\text{N}$ Ramsey and e$^{-}$ Ramsey protocols measure rotation-induced phase accumulation in nuclear and electronic spins, respectively~\cite{wang2024hyperfine,chen_protecting_2018}. The shaded region indicates the bias-field-enhanced regime of our protocol, where an additional bias field improves the gyroscope sensitivity. At fixed $B_0$, reducing the residual field $B_{\text{res}}$ improves the sensitivity.
}
    \label{fig:3}
\end{figure}

Figure~\ref{fig:3} shows how reducing the residual field improves the projected sensitivity. At $B_0=500~\mathrm{G}$ and $B_{\text{res}}=10~\mathrm{G}$, the predicted sensitivity is about $7\times10^{-3}~\mathrm{mdeg}/\sqrt{\mathrm{s}}$. Reducing $B_{\text{res}}$ to $2$ and $0.5~\mathrm{G}$ improves the sensitivity by factors of approximately 170 and 500, respectively, relative to hyperfine-enhanced sensing without a bias field at the same $B_0$. Substantial gains are possible over a broad range of laboratory fields well below the GSLAC, easing the requirements on field generation, spin initialization, and control.
In practice, magnetic-field inhomogeneity and fluctuations limit how small a residual field can be used. Spatial variations in $B_{\text{res}}$ produce a distribution of angular responses across the ensemble [Eq.~\eqref{eq:biasenhancement}], while temporal variations change the calibration. Near alignment, a transverse field fluctuation $\delta B_x$ produces the same first-order signal as a mechanical tilt $\delta B_x/B_0$. Increasing the angular gain therefore also amplifies this source of noise.

\textit{Discussion.---}
We have proposed a bias-field-enhanced nuclear-spin gyroscope that amplifies the response to rotation by engineering the nuclear-spin energy gap. The resulting eigenstates exhibit pronounced polarization reorientation in response to minute angular deviations between the NV axis and the external magnetic field. At $B_0=500~\mathrm{G}$ and $B_{\text{res}}=0.5~\mathrm{G}$, we predict a rotation-rate sensitivity of approximately $4.5\times10^{-4}~\mathrm{mdeg}/\sqrt{\mathrm{s}}$. At equal optical readout efficiency, this corresponds to gains of approximately $500$ over hyperfine-enhanced sensing and $10^4$ over nuclear-spin Ramsey sensing. Our analysis further reveals a trade-off between angular enhancement and nuclear polarization lifetime. At a given rotation rate, increasing the angular gain shortens the characteristic tilt time $\tau_\beta$, accelerating polarization loss through electron-spin relaxation. For sufficiently slow rotations, however, $\tau_\beta$ can remain much longer than $T_{\text{1e}}$ even at large angular gain, allowing the nuclear polarization lifetime to reach $10^2$ times the electron spin relaxation time.

The extended polarization lifetime offers an opportunity to improve sensitivity beyond the conservative estimates in Fig.~\ref{fig:3}. Exploiting this lifetime through longer interrogation sequences requires efficient mapping of the surviving nuclear polarization onto electron-spin populations for optical readout. Reinitializing the electron spin before readout \cite{kuan2025optical} could help recover the measurement contrast after electron-spin relaxation, although any accompanying disturbance of the nuclear polarization must be accounted for.

At small residual fields, the reduced nuclear-spin splitting can require longer pulses for spectrally selective control, making rotation-induced evolution during these pulses increasingly relevant to sequence design. Moreover, misalignment between the external field and the NV axis shifts the spin-transition frequencies, motivating adaptive control \cite{wang2024hyperfine} to maintain control fidelity. Reducing the residual field also increases the influence of magnetic-field fluctuations and spatial inhomogeneity on the enhancement factor. The choice of bias field therefore involves a trade-off between angular gain, control fidelity, and magnetic-field stability. With a suitably chosen bias field, our approach offers a route to high-precision inertial sensing on existing solid-state spin platforms.

\textit{Acknowledgements.---} We acknowledge Paola Cappellaro and Hanfeng Wang for fruitful discussions. This work was supported by the Fundamental Research Funds for the Central Universities, Peking University, and the Beijing Natural Science Foundation (QY260009).

\bibliography{maintext}

@misc{SOM,
  note = {See the Supplemental Material for the derivation of the enhancement factor, the analysis of nuclear polarization decay, and details of the numerical simulations.}
}

@article{eisenach2021cavity,
  title={Cavity-enhanced microwave readout of a solid-state spin sensor},
  author={Eisenach, Erik R and Barry, John F and O'Keeffe, Michael F and Schloss, Jennifer M and Steinecker, Matthew H and Englund, Dirk R and Braje, Danielle A},
  journal={Nat. Commun.},
  volume={12},
  number={1},
  pages={1357},
  year={2021},
  publisher={Nature Publishing Group},
  doi={10.1038/s41467-021-21256-7},
  url={https://doi.org/10.1038/s41467-021-21256-7}
}

@article{degen2017quantum,
  title={Quantum sensing},
  author={Degen, Christian L and Reinhard, Friedemann and Cappellaro, Paola},
  journal={Rev. Mod. Phys.},
  volume={89},
  number={3},
  pages={035002},
  year={2017},
  publisher={APS},
  doi={10.1103/RevModPhys.89.035002},
  url={https://doi.org/10.1103/RevModPhys.89.035002}
}

@article{savoie2018interleaved,
  title = {Interleaved atom interferometry for high-sensitivity inertial measurements},
  author = {Savoie, Denis and Altorio, Matteo and Fang, Bess and Sidorenkov, LA and Geiger, R{\'e}mi and Landragin, Arnaud},
  journal = {Sci. Adv.},
  volume = {4},
  number = {12},
  pages = {eaau7948},
  year = {2018},
  publisher = {American Association for the Advancement of Science},
  doi = {10.1126/sciadv.aau7948},
  url = {https://doi.org/10.1126/sciadv.aau7948}
}

@article{rovny2024nanoscale,
  title={Nanoscale diamond quantum sensors for many-body physics},
  author={Rovny, Jared and Gopalakrishnan, Sarang and Bleszynski Jayich, Ania C. and Maletinsky, Patrick and Demler, Eugene and de Leon, Nathalie P},
  journal={Nat. Rev. Phys.},
  volume={6},
  number={12},
  pages={753--768},
  year={2024},
  publisher={Nature Publishing Group},
  doi={10.1038/s42254-024-00775-4},
  url={https://doi.org/10.1038/s42254-024-00775-4}
}

@article{shaeffer2013mems,
  title = {MEMS inertial sensors: A tutorial overview},
  author = {Shaeffer, Derek K},
  journal = {IEEE Commun. Mag.},
  volume = {51},
  number = {4},
  pages = {100--109},
  year = {2013},
  publisher = {IEEE},
  doi = {10.1109/MCOM.2013.6495768},
  url = {https://doi.org/10.1109/MCOM.2013.6495768}
}

@article{dutta2016continuous,
  title = {Continuous cold-atom inertial sensor with 1 nrad/sec rotation stability},
  author = {Dutta, I and Savoie, D and Fang, B and Venon, B and Garrido Alzar, CL and Geiger, R and Landragin, A},
  journal = {Phys. Rev. Lett.},
  volume = {116},
  number = {18},
  pages = {183003},
  year = {2016},
  publisher = {APS},
  doi = {10.1103/PhysRevLett.116.183003},
  url = {https://doi.org/10.1103/PhysRevLett.116.183003}
}

@article{schreiber2013invited,
  title = {Invited review article: Large ring lasers for rotation sensing},
  author = {Schreiber, Karl Ulrich and Wells, Jon-Paul R},
  journal = {Rev. Sci. Instrum.},
  volume = {84},
  number = {4},
  pages = {041101},
  year = {2013},
  publisher = {AIP Publishing},
  doi = {10.1063/1.4798216},
  url = {https://doi.org/10.1063/1.4798216}
}

@article{dickerson2013multi,
  title = {Multiaxis inertial sensing with long-time point source atom interferometry},
  author = {Dickerson, Susannah M and Hogan, Jason M and Sugarbaker, Alex and Johnson, David M. S. and Kasevich, Mark A},
  journal = {Phys. Rev. Lett.},
  volume = {111},
  number = {8},
  pages = {083001},
  year = {2013},
  doi = {10.1103/PhysRevLett.111.083001},
  url = {https://doi.org/10.1103/PhysRevLett.111.083001}
}

@article{maze2008nanoscale,
  title = {Nanoscale magnetic sensing with an individual electronic spin in diamond},
  author = {Maze, Jeronimo R and Stanwix, Paul L and Hodges, James S and Hong, Seungpyo and Taylor, Jacob M and Cappellaro, Paola and Jiang, Liang and Dutt, MV Gurudev and Togan, Emre and Zibrov, AS and others},
  journal = {Nature},
  volume = {455},
  number = {7213},
  pages = {644--647},
  year = {2008},
  publisher = {Nature Publishing Group UK London},
  doi = {10.1038/nature07279},
  url = {https://doi.org/10.1038/nature07279}
}

@article{thiel2019probing,
  title = {Probing magnetism in 2D materials at the nanoscale with single-spin microscopy},
  author = {Thiel, Lucas and Wang, Zhe and Tschudin, M{\"a}rta A and Rohner, Dominik and Guti{\'e}rrez-Lezama, Ignacio and Ubrig, Nicolas and Gibertini, Marco and Giannini, Enrico and Morpurgo, Alberto F and Maletinsky, Patrick},
  journal = {Science},
  volume = {364},
  number = {6444},
  pages = {973--976},
  year = {2019},
  publisher = {American Association for the Advancement of Science},
  doi = {10.1126/science.aav6926},
  url = {https://doi.org/10.1126/science.aav6926}
}

@article{ajoy2012stable,
  title = {Stable three-axis nuclear-spin gyroscope in diamond},
  author = {Ajoy, Ashok and Cappellaro, Paola},
  journal = {Phys. Rev. A},
  volume = {86},
  number = {6},
  pages = {062104},
  year = {2012},
  publisher = {APS},
  doi = {10.1103/PhysRevA.86.062104},
  url = {https://doi.org/10.1103/PhysRevA.86.062104}
}

@article{ledbetter2012gyroscopes,
  title = {Gyroscopes based on nitrogen-vacancy centers in diamond},
  author = {Ledbetter, MP and Jensen, Kasper and Fischer, Ran and Jarmola, Andrey and Budker, Dmitry},
  journal = {Phys. Rev. A},
  volume = {86},
  number = {5},
  pages = {052116},
  year = {2012},
  publisher = {APS},
  doi = {10.1103/PhysRevA.86.052116},
  url = {https://doi.org/10.1103/PhysRevA.86.052116}
}

@article{chen2015measurement,
  title = {Measurement of transverse hyperfine interaction by forbidden transitions},
  author = {Chen, Mo and Hirose, Masashi and Cappellaro, Paola},
  journal = {Phys. Rev. B},
  volume = {92},
  number = {2},
  pages = {020101},
  year = {2015},
  publisher = {APS},
  doi = {10.1103/PhysRevB.92.020101},
  url = {https://doi.org/10.1103/PhysRevB.92.020101}
}

@article{sangtawesin2016hyperfine,
  title = {Hyperfine-enhanced gyromagnetic ratio of a nuclear spin in diamond},
  author = {Sangtawesin, S and McLellan, CA and Myers, BA and Bleszynski Jayich, Ania C. and Awschalom, DD and Petta, Jason R},
  journal = {New J. Phys.},
  volume = {18},
  number = {8},
  pages = {083016},
  year = {2016},
  publisher = {IOP Publishing},
  doi = {10.1088/1367-2630/18/8/083016},
  url = {https://doi.org/10.1088/1367-2630/18/8/083016}
}

@article{escobar2018r,
  title = {R-ADVANCE: rapid adaptive prediction for vision-based autonomous navigation, control, and evasion},
  author = {Escobar-Alvarez, Hector D and Johnson, Neil and Hebble, Tom and Klingebiel, Karl and Quintero, Steven AP and Regenstein, Jacob and Browning, N Andrew},
  journal = {J. Field Robot.},
  volume = {35},
  number = {1},
  pages = {91--100},
  year = {2018},
  publisher = {Wiley Online Library},
  doi = {10.1002/rob.21744},
  url = {https://doi.org/10.1002/rob.21744}
}

@article{wang2021nanoscale,
  title = {Nanoscale vector AC magnetometry with a single nitrogen-vacancy center in diamond},
  author = {Wang, Guoqing and Liu, Yi-Xiang and Zhu, Yuan and Cappellaro, Paola},
  journal = {Nano Lett.},
  volume = {21},
  number = {12},
  pages = {5143--5150},
  year = {2021},
  publisher = {ACS Publications},
  doi = {10.1021/acs.nanolett.1c01165},
  url = {https://doi.org/10.1021/acs.nanolett.1c01165}
}

@article{soshenko2021nuclear,
  title = {Nuclear spin gyroscope based on the nitrogen vacancy center in diamond},
  author = {Soshenko, Vladimir V and Bolshedvorskii, Stepan V and Rubinas, Olga and Sorokin, Vadim N and Smolyaninov, Andrey N and Vorobyov, Vadim V and Akimov, Alexey V},
  journal = {Phys. Rev. Lett.},
  volume = {126},
  number = {19},
  pages = {197702},
  year = {2021},
  publisher = {APS},
  doi = {10.1103/PhysRevLett.126.197702},
  url = {https://doi.org/10.1103/PhysRevLett.126.197702}
}

@article{jarmola2021demonstration,
  title = {Demonstration of diamond nuclear spin gyroscope},
  author = {Jarmola, Andrey and Lourette, Sean and Acosta, Victor M and Birdwell, A Glen and Bl{\"u}mler, Peter and Budker, Dmitry and Ivanov, Tony and Malinovsky, Vladimir S},
  journal = {Sci. Adv.},
  volume = {7},
  number = {43},
  pages = {eabl3840},
  year = {2021},
  publisher = {American Association for the Advancement of Science},
  doi = {10.1126/sciadv.abl3840},
  url = {https://doi.org/10.1126/sciadv.abl3840}
}

@article{wang2022sensing,
  title = {Sensing of arbitrary-frequency fields using a quantum mixer},
  author = {Wang, Guoqing and Liu, Yi-Xiang and Schloss, Jennifer M and Alsid, Scott T and Braje, Danielle A and Cappellaro, Paola},
  journal = {Phys. Rev. X},
  volume = {12},
  number = {2},
  pages = {021061},
  year = {2022},
  publisher = {APS},
  doi = {10.1103/PhysRevX.12.021061},
  url = {https://doi.org/10.1103/PhysRevX.12.021061}
}

@article{oon2022ramsey,
  title = {Ramsey envelope modulation in NV diamond magnetometry},
  author = {Oon, Jner Tzern and Tang, Jiashen and Hart, Connor A and Olsson, Kevin S and Turner, Matthew J and Schloss, Jennifer M and Walsworth, Ronald L},
  journal = {Phys. Rev. B},
  volume = {106},
  number = {5},
  pages = {054110},
  year = {2022},
  publisher = {APS},
  doi = {10.1103/PhysRevB.106.054110},
  url = {https://doi.org/10.1103/PhysRevB.106.054110}
}

@article{wang2024hyperfine,
  title = {Hyperfine-enhanced gyroscope based on solid-state spins},
  author = {Wang, Guoqing and Nguyen, Minh-Thi and Cappellaro, Paola},
  journal = {Phys. Rev. Lett.},
  volume = {133},
  number = {15},
  pages = {150801},
  year = {2024},
  publisher = {APS},
  doi = {10.1103/PhysRevLett.133.150801},
  url = {https://doi.org/10.1103/PhysRevLett.133.150801}
}

@article{wang2024emulated,
  title = {Emulated nuclear spin gyroscope with {$^{15}\mathrm{N}$-V} centers in diamond},
  author = {Wang, Guoqing and Nguyen, Minh-Thi and deQuilettes, Dane W and Price, Eden and Hu, Zhiyao and Braje, Danielle A and Cappellaro, Paola},
  journal = {Phys. Rev. Appl.},
  volume = {22},
  number = {4},
  pages = {044016},
  year = {2024},
  publisher = {APS},
  doi = {10.1103/PhysRevApplied.22.044016},
  url = {https://doi.org/10.1103/PhysRevApplied.22.044016}
}

@article{wang2024spin,
  title = {A spin-refrigerated cavity quantum electrodynamic sensor},
  author = {Wang, Hanfeng and Tiwari, Kunal L and Jacobs, Kurt and Judy, Michael and Zhang, Xin and Englund, Dirk R and Trusheim, Matthew E},
  journal = {Nat. Commun.},
  volume = {15},
  number = {1},
  pages = {10320},
  year = {2024},
  publisher = {Nature Publishing Group UK London},
  doi = {10.1038/s41467-024-54333-8},
  url = {https://doi.org/10.1038/s41467-024-54333-8}
}

@article{wang2025cavity,
  title = {Cavity-enhanced solid-state nuclear spin gyroscope},
  author = {Wang, Hanfeng and Wu, Shuang and Jacobs, Kurt and Duan, Yuqin and Englund, Dirk R and Trusheim, Matthew E},
  journal = {Phys. Rev. Lett.},
  volume = {134},
  number = {18},
  pages = {183603},
  year = {2025},
  publisher = {APS},
  doi = {10.1103/PhysRevLett.134.183603},
  url = {https://doi.org/10.1103/PhysRevLett.134.183603}
}

@article{kuan2025optical,
  title={Optical readout of coherent nuclear spins in diamond coupled to electronic spins in a thermal state},
  author={Kuan, Johnathan and Fuchs, Gregory D},
  journal={Physical Review Applied},
  volume={24},
  number={6},
  pages={064059},
  year={2025},
  publisher={APS},
  url = {https://doi.org/10.1103/76pr-366b}
}

@article{chen_protecting_2018,
  title = {Protecting Solid-State Spins from a Strongly Coupled Environment},
  author = {Chen, Mo and Sun, Won Kyu Calvin and Saha, Kasturi and Jaskula, Jean-Christophe and Cappellaro, Paola},
  year = 2018,
  month = jun,
  journal = {New J. Phys.},
  volume = 20,
  number = 6,
  pages = {063011},
  doi = {10.1088/1367-2630/aac542},
  issn = {1367-2630},
  url = {https://doi.org/10.1088/1367-2630/aac542}
}

\end{document}